\documentclass[doublespacing,twoside,12pt]{article}
\usepackage{amsbsy,amsmath,amssymb,amsthm,bm,color,dashrule,extarrows,float,graphicx,lineno,longtable,lscape,mathrsfs,multicol,multirow,placeins, tabu,threeparttable,times,verbatim}
\usepackage[figuresright]{rotating}

\usepackage[sf,tiny,center]{titlesec}
\usepackage[authoryear]{natbib}

\usepackage{setspace}
\usepackage[margin=0.8in]{geometry}

\usepackage{amsmath} 

\usepackage{authblk}
\usepackage{algorithm}
\usepackage{algpseudocode}
\usepackage{enumitem}
\usepackage{booktabs}
\usepackage{graphicx} %
\usepackage{subcaption} %

\usepackage{graphicx} %

\usepackage{booktabs} %

\usepackage{booktabs}
\usepackage{multirow}
\usepackage{booktabs}
\usepackage{siunitx}
\usepackage{etoolbox}
\usepackage[table]{xcolor}
\usepackage[english]{babel}
\usepackage{caption}
\usepackage{adjustbox}
\usepackage{array}
\newtheorem{theorem}{Theorem}

\newtheorem{proposition}{Proposition}
\usepackage{enumitem}
\usepackage[colorlinks,citecolor=blue,urlcolor=blue]{hyperref}
\newcommand{\bB}{{\bm B}}

\newcommand{\bE}{{\bm E}}
\newcommand{\bY}{{\bm Y}}

\newcommand{\bX}{{\bm X}}

\newcommand{\bq}{{\bm q}}

\renewcommand{\baselinestretch}{1.5}

\def\*{$\!\!^{^{^{\displaystyle *}}}$}

\def\bqe{\begin{eqnarray}}
\def\bq{\begin{equation}}
\def\boxit#1{\vbox{\hrule\hbox{\vrule\kern6pt\vbox{\kern6pt#1\kern6pt}\kern6pt\vrule}\hrule}}

\def\eq{\end{equation}}
\def\eqe{\end{eqnarray}}
\def\hat{\widehat}

\def\singlespace{\def\baselinestretch{1}\@normalsize}
\def\squarebox#1{\hbox to #1{\hfill\vbox to #1{\vfill}}}

\def\tilde{\widetilde}

\newtheorem{assumption}{\bf Assumption}

\newtheorem{Rem}{\underline{\bf Remark}}

\allowdisplaybreaks
\DeclareGraphicsExtensions{.eps,.ps,.jpg,.bmp}
\makeatletter
\titleformat*{\subsection}{\itshape\filcenter}
\newcounter{cond}[section]

\title{Nuclear-Norm Regularized Model Averaging for High-Dimensional Matrix Responses}

\author[a]{Yi Dong}
\author[b]{Jun Liao}
\author[c]{Alan T. K. Wan}
\author[a]{Wei Zhao}
\affil[a]{Zhongtai Securities Institute for Financial Studies, Shandong University
            }

\affil[b]{Center for Applied Statistics and School of Statistics, Renmin University of China
            }
\affil[c]{Department of Decision Analytics and Operations, City University of Hong Kong
            }

\begin{document}
\setlength{\baselineskip}{19pt}

\date{\today}
\date{}

\maketitle

\begin{abstract}

Matrix-valued responses arise naturally in biomedical studies, particularly in neuroimaging, where preserving the two-way structure of the outcome is often crucial for interpretation and estimation. We propose a model averaging framework for matrix-response regression that jointly accounts for model uncertainty arising from both covariate selection and tuning-parameter choice. Candidate models are constructed from different covariate subsets as well as along regularization paths under a common covariate structure, and the aggregation weights are determined by cross-validation. Under mild regularity conditions, we establish several asymptotic properties for the resulting estimator. Our theory extends model averaging to matrix-response regression and, as a special case, provides theoretical support for cross-validation-based tuning-parameter selection, whose theory remains underdeveloped.  Simulations and an application to a neuroimaging study further demonstrate the effectiveness of the proposed method.
\end{abstract}


\section{Introduction}\label{sec:intro}

Recent biomedical studies often collect imaging,  neurocognitive, and clinical measurements from increasingly large cohorts. In many such applications, the outcome of interest is naturally represented as a matrix rather than a scalar or a vector. Examples include surface-based morphometric summaries, region-by-feature imaging measurements, and other structured outcomes arising in neuroimaging and  biomedical studies \citep[see, for example,][]{Stein2010,Vounou2010,Vounou2012}.

Such settings motivate matrix-response regression, in which a matrix-valued response is related to a set of explanatory variables while preserving the intrinsic two-way structure of the outcome. Compared to analyses based on vectorization, modeling the response in matrix form can better exploit structural information and may lead to more interpretable and more efficient procedures.
A variety of methods for matrix-response regression have been proposed in recent years, including the approaches of \cite{Zhu2014,Ding2018,Kong2020}.

Despite these developments, matrix-response regression still faces two major forms of model uncertainty. The first source of uncertainty is variable uncertainty. In biomedical studies, the relevant covariate structure is often only partially understood, and the set of relevant predictors may not be known a priori \citep{Saeys2007,Witten2010}. Including too many variables may lead to an overly complex model and inflating estimation variance, whereas including too few may omit important predictors and introduce substantial bias. Thus, variable selection entails a  bias-variance tradeoff and may cause information loss by discarding potentially useful covariates.

The second source of uncertainty arises from the tuning parameter. Because matrix responses usually possess intrinsic matrix structure, such as high dimensionality or low rank, some form of regularization is typically required to stabilize estimation and improve prediction. Accordingly, tuning-parameter selection in regularized estimation becomes an important issue. In practice, cross-validation or an information-based criterion is often used to choose the tuning parameter, after which the penalized optimization problem is solved based on the selected value. However, although these approaches are widely used, they still face two major challenges. First, as noted by \citet{Kong2020}, relying on a single tuning parameter often fails to adequately balance estimation bias and variance, especially when the parameter space is large. Consequently, uncertainty may arise from the degree of regularization imposed on the estimator, and standard approaches that select  a single tuning parameter may therefore be unstable. Second, although tuning-parameter selection is widely used in practice and often works well empirically, its theoretical properties are still not fully understood in regularized estimation, particularly for structured-response problems. Existing theory has mainly focused on information-criterion-based selection in penalized likelihood settings \citep{Flynn2013}. By contrast, theoretical results for the more widely used cross-validation-based tuning-parameter selection, as well as for more general loss functions, remain largely unexplored even in scalar-response settings. Such results are even more limited for matrix-response regression.

Model averaging offers an effective way to address model uncertainty and has been widely used across various data types and prediction problems. It has been shown to improve performance by combining information from multiple candidate models rather than relying on a single selected one  \citep{Hansen2007,Hansen2012,Hjort2003}. However, most existing model averaging methods are developed for scalar-response settings, and applications to matrix-valued data remain limited. Recently, \citet{Bu2025} studied model averaging with tensor covariates under a CP decomposition framework. Nevertheless, model averaging for matrix-response regression has received limited attention.

In addition, most existing work on model averaging focuses on variable uncertainty, whereas much less attention has been paid to uncertainty induced by tuning-parameter selection. Related ideas were considered by \citet{feng2020}, who studied nested model averaging along the solution path in high-dimensional linear regression. Their work suggests that candidate models generated by varying the tuning parameter can be useful for model averaging. However, the theoretical properties of such procedures remain largely unexplored, especially in matrix-response regression. This extension is nontrivial, because candidate models along a regularization path arise from structured, high-dimensional estimation, and their analysis is complicated by both the complexity of the matrix-valued response and the non-smoothness of nuclear-norm regularization.

From another perspective, tuning-parameter selection can be viewed as a degenerate form of averaging that assigns all weight to a single candidate model. Since theoretical results for cross-validation-based tuning-parameter selection remain scarce, especially for structured-response problems, it is natural to develop its theory within a broader model averaging framework. In this way, the resulting theory encompasses tuning-parameter selection as a special case.

Motivated by the above challenges and gaps, we propose a novel model averaging approach for matrix-response regression. The proposed method provides a unified framework that effectively handles uncertainty arising from both the covariate set and the tuning parameter. In particular, it covers candidate models based on varying covariate subsets as well as those generated along a regularization path under a common covariate structure. Model weights are selected by $K$-fold cross-validation without imposing the simplex constraint. Under suitable conditions, we establish asymptotic optimality of the resulting predictor, consistency of the estimated weights, and convergence properties of the estimator. These results extend model averaging theory to matrix-response regression and provide a theoretical foundation for cross-validation-based tuning-parameter selection and model averaging. Simulation studies demonstrate that the proposed method achieves smaller prediction error and more stable predictive performance than competing methods in finite samples. An application to hippocampal neuroimaging data further illustrates the practical utility of our approach.

The main contributions of this paper are threefold.  First, unlike the common practice of treating the tuning parameter as a fixed hyperparameter, we view it as a source of model uncertainty. Within a model averaging framework, we construct candidate models based on different tuning parameters and use $K$-fold cross-validation to determine the optimal weights, thereby accommodating the uncertainty induced by tuning-parameter selection. We derive several asymptotic properties for the resulting model averaging estimator, and further show that the theory for tuning-parameter selection, which is still not fully developed, follows as a special case.  Second, in matrix-response regression, we account for model uncertainty arising from both the covariate set and the tuning parameter by constructing candidate models across covariate subsets and tuning-parameter values, thereby yielding a more comprehensive and robust prediction framework. Third, we extend model averaging theory to matrix-response regression. This is nontrivial because the candidate models arise from structured, high-dimensional estimation, and their analysis is complicated by both the matrix-valued nature of the response and the nonsmoothness of nuclear-norm regularization.


\section{Related Work}\label{sec:literature}

To further clarify the contributions of this work, we compare it with three related lines
of research.

The first concerns matrix-response regression. Existing methods for matrix-response data can be broadly divided into marginal and joint modeling approaches. Marginal methods fit separate regressions for individual response entries given the covariates \citep{Stein2010,Hibar2011}. Joint modeling approaches directly relate the matrix-valued response to the covariates, including classical matrix-response regression models \citep{Viroli2012,Ding2014,Ding2018,Hu2021} and regularized methods for high-dimensional settings \citep{Vounou2010,Vounou2012,Zhu2014,Kong2020}. However, although \citet{Kong2020} noted that relying on a single tuning parameter often fails to balance bias and variance, and biomedical studies suggest that the relevant covariate structure is often only partially understood, relatively little work has addressed robust prediction for matrix-response regression from a model-uncertainty perspective. In this paper, our proposed method accommodates uncertainty arising from both the covariate set and the tuning parameter, thereby providing a more flexible and robust tool for matrix-response regression.

The second line of research concerns model averaging. Model averaging provides a natural alternative to selecting a single model by combining information across a collection of candidate models. A substantial body of work has been developed for scalar-response regression, beginning with foundational studies of frequentist model averaging \citep{Hjort2003,Hansen2007,Hansen2012}. Subsequent developments considered weight selection based on prediction criteria and cross-validation \citep{Gao2016,liao.zong.ea:2019,Liao2020,Zhang2023,Yu2025}, as well as statistical inference after model averaging \citep{Zhang2019}. Model averaging has also been extended to high-dimensional and regularized regression settings {\citep{Ando2014,Ando2017,Zhao2020,wang2023jackknife,wan2025}}, as well as  other flexible modeling frameworks \citep{Zhang2016,Zhang2018,Zhu2019,Liao2023,Zhu2023}.
{However, the aforementioned  studies primarily focus on variable uncertainty, constructing candidate models from different covariate combinations. In comparison, candidate sets derived from tuning-parameter uncertainty have received little attention. \cite{feng2020} explored this idea in high-dimensional linear regression by performing nested model averaging along the solution path, and their results suggest that such candidates can be effective. However, the corresponding theory is still underdeveloped, especially for matrix-response regression.}
More recently, model averaging has also been studied in tensor data analysis. For example, \citet{Bu2025} explored model averaging with tensor covariates under a CP decomposition framework.   Despite these developments, model averaging for matrix-response regression remains largely unexplored. {In this paper, we consider matrix-valued responses under nuclear-norm regularization. To account for both variable uncertainty and tuning-parameter uncertainty, we construct a candidate model set with different subsets of covariates and different candidate tuning parameters, and establish the corresponding large-sample theory.}

The third line of research concerns tuning-parameter selection. In regularized estimation, the tuning parameter is typically treated as a fixed hyperparameter and selected by cross-validation or information criteria. Classical references include \cite{Akaike1974},  \cite{Stone1974},  \cite{Schwarz1978}, \cite{GolubHeathWahba1979}, and  \cite{ArlotCelisse2010}. Existing theory has mainly focused on information-criterion-based selection in penalized likelihood settings \citep{Flynn2013}, whereas theoretical results for cross-validation-based tuning-parameter selection remain much less developed, especially for  matrix-response regression problems. {Different from this line of work, we do not select a single tuning parameter beforehand. Instead, we regard candidate tuning parameters as a source of model uncertainty and use them to generate candidate model. On this basis, we propose a novel model averaging approach and establish asymptotic optimality, convergence rates, and the exclusion of underfitted models. The theory for tuning-parameter selection is then obtained as a special case of our more general framework.

}

\section{Model and Notations}\label{sec:model}

We consider $n$ independent observations $\mathcal{D}=\{(\bX_i, \bY_i): i = 1, \ldots, n\}$, where
$\bX_i = (X_{i1}, \ldots, X_{is})^\top$ is an $s$-dimensional covariate vector and
$\bY_i \in \mathbb{R}^{p \times q}$ is a matrix-valued response. To characterize the association between $\bY_i$ and $\bX_i$, we introduce the following working matrix linear regression model,
\begin{equation}\label{2-1}
\bY_i = \sum_{l=1}^s X_{il} \bB_l + \bE_i = \bm{\mu}_i + \bE_i,
\end{equation}
where
$\bm{\mu}_i = \sum_{l=1}^s X_{il} \bB_l$, $\bB_l \in \mathbb{R}^{p \times q}$ is an unknown coefficient matrix for $l = 1, \ldots, s$, and $\bE_i \in \mathbb{R}^{p \times q}$ is a random error matrix satisfying
$\mathbb{E}(\bE_i ) = \bm 0$.
The model \eqref{2-1} is adopted as a working approximation to the conditional mean structure of $\bY_i$ given $\bX_i$, and is not assumed to be correctly specified.

Since each coefficient matrix $\bm{B}_l$ contains $p \times q$ unknown parameters, unrestricted estimation can be inefficient when $p$ and $q$ are moderate or large. In many applications, however, the covariate effects are driven by only a few latent factors, so that the coefficient matrices may admit a low-rank representation or approximation \citep{Bunea2012}. To exploit this parsimonious structure, \citet{Kong2020} proposed a nuclear-norm-penalized estimator.
Specifically, let
$\bm{B} = [\bm{B}_1, \ldots, \bm{B}_s]\in \mathbb{R}^{p \times qs}$.
The estimator is defined as
\begin{equation}
\widehat{\bm{B}}=\arg\min_{\bm{B}}\left\{\frac{1}{2n}\sum_{i=1}^{n}\left\|\bm{Y}_i - \sum_{l=1}^{s}X_{il}\bm{B}_l
\right\|_F^2+\lambda \sum_{l=1}^{s}\|\bm{B}_l\|_*\right\},
\label{2-2}
\end{equation}
where $\|\cdot\|_*$ and $\|\cdot\|_F$ denote the nuclear norm and Frobenius norm, respectively, and $\lambda > 0$ is a tuning parameter. \citet{Kong2020} solved this optimization problem using a Nesterov gradient algorithm with closed-form updates at each iteration.

While \eqref{2-2} effectively exploits the potential low-rank structure of the coefficient matrices, it is based on a single covariate specification and a single tuning parameter.
In practice,  different choices of covariates and tuning parameters may lead to different fitted models and different bias-variance trade-offs. Consequently, relying on a single fitted model may result in suboptimal prediction. This motivates the model averaging approach  developed in the next section.

\section{Proposed Model Averaging Method}\label{sec:MLMA}

In this section, we propose a model averaging method for predicting the response matrix corresponding to a new covariate vector $\bm{X}_{n+1}=(X_{n+1,1},\dots,X_{n+1,s})^\top$. Specifically, we first describe how the candidate models are constructed in Section \ref{sec:candidate}, then develop the model averaging procedure in Section \ref{sec:ma}. We next propose a criterion for selecting the model weights in Section \ref{sec:weight},  finally summarize the complete procedure in Section \ref{sec:algorithm}.

\subsection{Construction of Candidate Models}\label{sec:candidate}

As discussed above, in modeling and predicting matrix-valued responses, both the choice of covariates and the choice of tuning parameters may produce different estimators and predictors, thereby introducing model uncertainty. To accommodate these two sources of uncertainty simultaneously, we construct the candidate models from different combinations of covariate subsets and tuning parameter values.

Specifically, let $M$ denote the total number of candidate models under consideration. For the $m$th candidate model, $m = 1, \ldots, M$, let $\mathcal{C}_m \subseteq \mathcal{C}=\{1, \ldots, s\}$ be the index set of included covariates, and let $\lambda_m$ be the associated tuning parameter. The $m$th candidate model is therefore indexed by the pair $(\mathcal{C}_m, \lambda_m)$, allowing the candidate model set to accommodate uncertainty in both covariate selection and tuning parameter choice.

This construction encompasses two important special cases. When $\lambda_m = \lambda$ for all $m$, the candidate models differ only through the covariate subsets $\mathcal{C}_m$,
as in classical subset-based model averaging \citep{Hansen2007,Hansen2012,Ando2014}.
When $\mathcal{C}_m = \mathcal{C}$ for all $m$, the candidate models differ only through the tuning parameters $\lambda_m$, corresponding to averaging over models along a regularization path \citep{feng2020}.

\subsection{Model Averaging Procedure}\label{sec:ma}

Based on the candidate model construction described above, for each candidate model $m$, $m=1,\ldots,M$, we estimate the corresponding coefficient matrices using a nuclear-norm-penalized regression criterion analogous to \eqref{2-2}.
Specifically, let
$\bm{B}_{(m)}=\bigl[\bm{B}_{(m),l}: l \in \mathcal{C}_m\bigr]\in\mathbb{R}^{p \times q|\mathcal{C}_m|}$ denote the collection of coefficient matrices associated with the $m$th candidate model, where $\bm{B}_{(m),l}$ is the coefficient matrix corresponding to covariate $l$ and $|\mathcal{A}|$ denotes the cardinality of $\mathcal{A}$. An estimator of $\bm{B}_{(m)}$, denoted by $\hat{\bm{B}}_{(m)}=\bigl[\hat{\bm{B}}_{(m),l}: l \in \mathcal{C}_m
\bigr]$, is obtained by solving
\begin{equation}\label{hatBm}
\hat{\bm{B}}_{(m)}=\arg\min_{\bm{B}_{(m)}}\left\{\frac{1}{2n}\sum_{i=1}^n\left\|\bm{Y}_i
-\sum_{l \in \mathcal{C}_m} X_{il}\bm{B}_{(m),l}\right\|_F^2+\lambda_m\sum_{l \in \mathcal{C}_m}\|\bm{B}_{(m),l}\|_*\right\}.
\end{equation}
{Here, $\lambda_m$ is not selected by a tuning procedure; rather, it is a given candidate tuning parameter value associated with the $m$th candidate model.} Thus, the uncertainty due to tuning parameter choice is incorporated into the construction of the candidate model set and is subsequently addressed through model averaging.

For a new covariate vector $\bm{X}_{n+1} = (X_{n+1,1}, \ldots, X_{n+1,s})^\top$, each candidate model yields a candidate-specific prediction
\begin{equation}
\hat{\bm{\mu}}_{(m),n+1}=\sum_{l \in \mathcal{C}_m} X_{n+1,l}\hat{\bm{B}}_{(m),l}, \ m=1,\dots,M.
\label{3-2}
\end{equation}
We  combine these predictions to construct the proposed model averaging predictor,
\begin{equation}
\hat{\bm{\mu}}_{n+1}(\bm{w})=\sum_{m=1}^M w_m \hat{\bm{\mu}}_{(m),n+1},
\label{3-1}
\end{equation}
where $\bm{w} = (w_1, \ldots, w_M)^\top \in \mathcal{W}$ and $\mathcal{W}= [0,1]^M$.

Unlike conventional model averaging methods that impose the constraint $\sum_{m=1}^M w_m = 1$, we allow the weight vector to lie in $\mathcal{W} = [0,1]^M$. This unconstrained formulation has been adopted in the model averaging literature and provides greater flexibility in combining candidate models; see, for example, \cite{Ando2014,wang2023jackknife}. The advantage of this formulation is also reflected by the simulation results in Section  \ref{sec:simulation}.

As seen from \eqref{3-1}, the model averaging predictor depends on the choice of the weight vector $\bm{w}$. We next propose a method for estimating the optimal weights.

\subsection{Weight Selection}\label{sec:weight}

To determine the model averaging weights, we minimize a $K$-fold cross-validation criterion. Specifically, the sample
$\mathcal{D}=\{(\bm{X}_i,\bm{Y}_i): i=1,\ldots,n\}$ is randomly partitioned into $K$ mutually exclusive and collectively exhaustive subsets, with $2 \leq K \leq n$. Let $\mathcal{I}_k$ denote the index set of observations in the $k$th fold. For each candidate model $m=1,\ldots,M$ and each fold $k=1,\ldots,K$, let $\hat{\bm{B}}^{[-k]}_{(m)}=[\hat{\bm{B}}^{[-k]}_{(m),l}: l \in \mathcal{C}_m] \in \mathbb{R}^{p \times q|\mathcal{C}_m|}$ denote the estimator of $\bm{B}_{(m)}$ obtained from the training sample excluding the $k$th fold, that is,
\begin{equation}
\hat{\bm{B}}^{[-k]}_{(m)}=\arg\min_{\bm{B}_{(m)}}\left\{\frac{1}{2(n-|\mathcal I_k|)}\sum_{i \notin\mathcal{I}_k}\left\|\bm{Y}_i-\sum_{l \in \mathcal{C}_m} X_{il}\bm{B}_{(m),l}
\right\|_F^2+\lambda_m \sum_{l \in \mathcal{C}_m}\|\bm{B}_{(m),l}\|_*\right\}.
\end{equation}

For each observation $i=1,\ldots,n$, let $k(i)\in\{1,\ldots,K\}$ denote the index of the fold containing observation $i$. Then the cross-validated prediction for $\bm{Y}_i$ under the $m$th candidate model is
$\tilde{\bm{\mu}}_{(m),i}=\tilde{\bm{\mu}}^{[-k(i)]}_{(m),i}=\sum_{l \in \mathcal{C}_m} X_{il}\hat{\bm{B}}^{[-k(i)]}_{(m),l}$,
and the associated model averaging prediction is
$\tilde{\bm{\mu}}_i(\bm{w})=\sum_{m=1}^M w_m \tilde{\bm{\mu}}_{(m),i}$.
Accordingly, the $K$-fold cross-validation criterion is defined as
\begin{equation}
CV(\bm{w})=\frac{1}{n}\sum_{i=1}^n\left\|\bm{Y}_i-\tilde{\bm{\mu}}_i(\bm{w})\right\|_F^2.
\end{equation}
The weight estimator is obtained by
\begin{equation}
\hat{\bm{w}}=
(\hat{w}_1,\ldots,\hat{w}_M)^\top=\arg\min_{\bm{w}\in\mathcal{W}} CV(\bm{w}),
\end{equation}
where $\hat{w}_m$ denotes the estimated weight assigned to the $m$th candidate model. The resulting model averaging predictor for the new observation is then given by
\begin{equation}
\hat{\bm{\mu}}_{n+1}(\hat{\bm{w}})=\sum_{m=1}^M \hat{w}_m \hat{\bm{\mu}}_{(m),n+1}.
\end{equation}

\subsection{Computational Procedure}\label{sec:algorithm}

The complete procedure of the proposed matrix-response model averaging (MRMA) method is summarized in Algorithm \ref{alg}.

\begin{algorithm}[h]
\caption{MRMA (Matrix-Response Model Averaging)}
\label{alg}
\begin{algorithmic}[1]
\State \textbf{Input:} Training data
$\{(\bm{X}_i, \bm{Y}_i): i=1,\ldots,n\}$,
candidate models
$\{(\mathcal{C}_m,\lambda_m): m=1,\ldots,M\}$,
and a new covariate vector $\bm{X}_{n+1}$.
\State \textbf{Output:} Model averaging prediction
$\hat{\bm{\mu}}_{n+1}(\hat{\bm{w}})$.

\For{$m=1,\ldots,M$}
    \State Estimate the coefficient matrices
    $\hat{\bm{B}}_{(m)}=[\hat{\bm{B}}_{(m),l}: l \in \mathcal{C}_m]$
    by solving \eqref{hatBm}.
    \State Compute the candidate-model prediction
    \[
    \hat{\bm{\mu}}_{(m),n+1}=\sum_{l \in \mathcal{C}_m}X_{n+1,l}\hat{\bm{B}}_{(m),l}.
    \]
\EndFor

\State Use $K$-fold cross-validation to obtain
\[
\hat{\bm{w}}=\arg\min_{\bm{w}\in\mathcal{W}} CV(\bm{w}).
\]

\State Compute the final model averaging prediction
\[
\hat{\bm{\mu}}_{n+1}(\hat{\bm{w}})=\sum_{m=1}^M \hat{w}_m\hat{\bm{\mu}}_{(m),n+1}.
\]
\end{algorithmic}
\end{algorithm}

\begin{Rem}
    In practice, the construction of the candidate model set $\{(\mathcal{C}_m,\lambda_m): m=1,\ldots,M\}$ is important. For the selection of covariate sets, one may consider either all $2^s-1$ nonempty subsets of the $s$ covariates or a nested sequence of $s$ candidate combinations. The construction of the candidate set for $\lambda$ is more data-dependent. A practical strategy is to first examine the model behavior over a relatively broad grid of $\lambda$ values, for example through regularization-path plots or predictive performance evaluations, and then restrict attention to a range of $\lambda$ values that yields acceptable predictive performance. Candidate values can subsequently be selected by taking equally spaced grid points within this range.
\end{Rem}

\begin{Rem}
    For the estimation of each candidate model, we adopt the method proposed by \cite{Kong2020}, which employs a Nesterov gradient algorithm to solve the optimization problem. This algorithm admits a closed-form update at each iteration and is therefore computationally efficient.
\end{Rem}

\section{Theoretical Properties}\label{sec:theory}

In this section, we present the asymptotic properties of the proposed method.
We assume a fixed number of candidate models $M$, and allow both $p$ and $q$ to diverge.
For a vector $\boldsymbol{v} = (v_1, \dots, v_s)^\top \in \mathbb{R}^s$, let $\|\boldsymbol{v}\| = \left(\sum_{j=1}^s v_j^2\right)^{1/2}$ denote its Euclidean norm.
For matrices $\boldsymbol{A} = (a_{ij}) \in \mathbb{R}^{p \times q}$ and $\boldsymbol{C} = (c_{ij}) \in \mathbb{R}^{p \times q}$, let $\langle \boldsymbol{A}, \boldsymbol{C} \rangle_F = \operatorname{tr}(\boldsymbol{A}^\top \boldsymbol{C})$ as the Frobenius inner product between $\boldsymbol{A}$ and $\boldsymbol{C}$, and let
$
\|\boldsymbol{A}\|_{\max} = \max_{1 \le i \le p,\ 1 \le j \le q} |a_{ij}|
$. Let $\|\boldsymbol{A}\|_{\mathrm{op}} = \sigma_{\max}(\boldsymbol{A})$ denote its operator norm, where $\sigma_{\max}(\boldsymbol{A})$ is the largest singular value of $\boldsymbol{A}$.
All limiting processes are taken with respect to $n \to \infty$.

\subsection{Asymptotic Optimality}

We first establish the asymptotic optimality of the proposed model averaging prediction.
Define the prediction risk function as $R(\bm{w}) = \mathbb{E} \| \hat{\boldsymbol{\mu}}_{n+1}(\bm{w}) - \boldsymbol{\mu}_{n+1} \|_F^2$. We need the following regularity conditions for Theorem 1.

\begin{assumption}
\label{assump1}
Suppose that $\max(p,q)=o(n)$. There exists a limiting value $\bm{B}_{(m)}^*$ for $\hat{\bm{B}}_{(m)}$ and a constant $C_1 < \infty$ such that, with probability tending to one,
\[
  \max_{1 \le m \le M}\|\hat{\bm{B}}_{(m)} - \bm{B}_{(m)}^*\|_F \le C_1 \frac{\sqrt{p} + \sqrt{q}}{\sqrt{n}}.
\]
\end{assumption}
Assumption \ref{assump1} is a high-level condition, which ensures that the estimator of $\bm{B}_{(m)}$ in each candidate model has a limit $\bm{B}_{(m)}^*$, where $\bm{B}_{(m)}^*$ might be interpreted as a pseudo-true value.
The convergence rate is from the estimation consistency results of \citet{Kong2020}.
 Specifically, allowing both $p$ and $q$ to diverge with $\max(p,q)=o(n)$ and
choosing the tuning parameter at the order
$\lambda_{m}\asymp(\sqrt{p}+\sqrt{q})/\sqrt{n}$, \citet{Kong2020} established
a non-asymptotic error bound for the nuclear-norm regularized estimator
$\hat{\bm{B}}_{(m)}$, which is similar to that in Assumption \ref{assump1}. This assumption can also be regarded as a special case of the results of \cite{Raskutti2019}, who derived non-asymptotic error bounds for a class of tensor regression models with sparse or low-rank penalties.

We next introduce some notations associated with the limiting value $\bm{B}_{(m)}^*=\bigl[\bm{B}_{(m),l}^*: l \in \mathcal{C}_m\bigr]\in\mathbb{R}^{p \times q|\mathcal{C}_m|}$. The prediction of \( \boldsymbol{\mu}_{n+1} \) based on the limiting value $\bm{B}_{(m)}^*$ in the \( m \)-th candidate model is
$
\boldsymbol{\mu}_{(m),n+1}^* = \sum_{l \in \mathcal{C}_m} \boldsymbol{X}_{(n+1)l} \boldsymbol{B}_{(m),l}^*,
$
and the corresponding model averaging prediction is
$
\boldsymbol{\mu}_{n+1}^*(\bm{w}) = \sum_{m=1}^M w_m \boldsymbol{\mu}_{(m),n+1}^*.
$
Since $n$ and $n-n/K$ are of the same order for any $K\in\{2,\ldots,n\}$, the  $\hat{\bm{B}}_{(m)}$ and $\hat{\bm{B}}_{(m)}^{[-k]}$ converge to the common limiting value $\bm{B}_{(m)}^*$.
Similarly, we define the prediction risk function \( R^*(\bm{w}) \) based on the limiting parameter values as
$
R^*(\bm{w}) = \mathbb{E} \left\| \boldsymbol{\mu}_{n+1}^*(\bm{w}) - \boldsymbol{\mu}_{n+1} \right\|_F^2
$.

\begin{assumption}
\label{assump2}
For $i = 1, \ldots, n$,
(i) $\mathbb{E}\left[\left\|\boldsymbol{X}_i\right\|^2\right] = O(1)$;
(ii) $\mathbb{E}\left[\left\|\boldsymbol{E}_i\right\|_F^2\right]=O(pq)$ ;
(iii) $\mathbb{E}\left[\left\|\boldsymbol{\mu}_i\right\|_F^2\right] $ and
$\mathbb{E}\left[\left\| \boldsymbol{\mu}_{(m),i}^* \right\|_F^2\right]$ are both $O\left(pq\right)$ for $m = 1, \ldots, M$.
\end{assumption}

\begin{assumption}
\label{assump3}
    $
  \xi^{-1}_n \sup_{\bm{w} \in \mathcal{W}} \left[ \left\| \hat{\boldsymbol{\mu}}_{n+1}(\bm{w}) - \boldsymbol{\mu}_{n+1} \right\|_F^2 - \left\| \boldsymbol{\mu}_{n+1}^*(\bm{w}) - \boldsymbol{\mu}_{n+1} \right\|_F^2 \right]
  $
 is uniformly integrable.
\end{assumption}

\begin{assumption}
\label{assump4}
$
 \operatorname{Var}\left( \langle \boldsymbol{\mu}^*_{(m),i}, \boldsymbol{\mu}^*_{(m'),i} \rangle_F \right)$, $
\operatorname{Var}\left( \langle \boldsymbol{\mu}_i, \boldsymbol{\mu}_i \rangle_F \right)
$, $
 \operatorname{Var}\left( \langle \boldsymbol{\mu}^*_{(m),i}, \boldsymbol{\mu}_i \rangle_F \right)
$ and $
\operatorname{Var}\left( \langle \boldsymbol{\mu}^*_{(m),i}, \boldsymbol{E}_i \rangle_F \right)$ are bounded by $O\!\left((pq)^2\right)$ uniformly for $m,m'=1,\dots,M$.
\end{assumption}

\begin{assumption}\label{assump5}
$n^{-1/2}pq\,\xi_n^{-1} = o(1)$, where $\xi_n = \inf_{\bm{w} \in \mathcal{W}} R^*(\bm{w})$.
\end{assumption}

\begin{assumption}\label{assump6}
The error matrices $\{\boldsymbol{E}_i\}_{i=1}^n$ are independent across $i$
and satisfy the following conditions.
\begin{enumerate}
\item[(i)] $\mathbb{E}(\boldsymbol{E}_i) = \bm{0}$, and the covariance
satisfies $\mathbb{E}\bigl[\operatorname{vec}(\boldsymbol{E}_i)
\operatorname{vec}(\boldsymbol{E}_i)^\top\bigr] = \sigma^2 I_{pq}$
for all $1 \le i \le n$. The covariates $\{\boldsymbol{X}_i\}_{i=1}^n$ are independent of the errors $\{\boldsymbol{E}_i\}_{i=1}^n$.
\item[(ii)]  The entries
$\{E_{i,jk} : 1 \le i \le n,\ 1 \le j \le p,\ 1 \le k \le q\}$ are mutually
independent subgaussian random variables with
$\max_{i,j,k} \|E_{i,jk}\|_{\psi_2} \le K_E$ for some constant
$K_E < \infty$, where $\|\cdot\|_{\psi_2}$ denotes the subgaussian norm.
\end{enumerate}
\end{assumption}

{Assumption \ref{assump2} imposes standard moment conditions. Part (i) is mild, whereas parts (ii)-(iii) require that the squared Frobenius norms of the errors and mean matrices be of order $O(pq)$, which is the natural scale of a $p \times q$ matrix. Since $\boldsymbol{Y}_i = \boldsymbol{\mu}_i + \boldsymbol{E}_i$ and $\mathbb{E}(\boldsymbol{E}_i) = \mathbf{0}$, it follows that $\mathbb{E}\|\boldsymbol{Y}_i\|_F^2 = O(pq)$, so the moment condition on the response $\boldsymbol{Y}_i$ follows from (ii) and (iii). Similar moment conditions appear in \citet{Zhang2023} and \citet{Bu2025}.
Assumption \ref{assump3} is a uniform integrability condition. Although this
assumption may not be straightforward, it is imposed only to ensure that the
expectation of the equation $  \xi^{-1}_n \sup_{\bm{w} \in \mathcal{W}} \left[ \left\| \hat{\boldsymbol{\mu}}_{n+1}(\bm{w}) - \boldsymbol{\mu}_{n+1} \right\|_F^2 - \left\| \boldsymbol{\mu}_{n+1}^*(\bm{w}) - \boldsymbol{\mu}_{n+1} \right\|_F^2 \right]$ is $o(1)$. A similar assumption is
used in Theorem 1 of \citet{Zhang2023}.
Assumption \ref{assump4} bounds the variances of the key inner products. Similar variance bounds are imposed in Assumption 4 of \citet{Zhang2023}.
Assumption \ref{assump5} imposes a restriction on the growth rate of \(pq\) relative to the sample size, specifying that \(pq\) grows at a rate no faster than \(n^{1/2}\xi_n\). It also requires the risk $\xi_n$ to be of order larger than $n^{-1/2}pq$. Hence, Assumption~\ref{assump5} implies   that the candidate models are misspecified. This assumption is similar to Condition 7 of \citet{Ando2014}, Condition C.6 of \citet{Zhang2016}, and Condition A3 of \citet{Ando2017}.
Assumption \ref{assump6} specifies the conditions on the error matrices.
Part (i) assumes zero mean and covariance $\sigma^2 \boldsymbol{I}_{pq}$ for the vectorized errors, together with independence between the covariates and the errors.
Part (ii) further imposes mutual independence and subgaussian tails on the entries of $\boldsymbol{E}_i$.
Similar assumptions appear in \citet{Kong2020}.}

\begin{theorem}
\label{thm1}
Under Assumptions \ref{assump1}--\ref{assump6}, we have
\[
\frac{R(\hat{\bm{w}})}{\inf_{\bm{w} \in \mathcal{W}} R(\bm{w})} \to 1 \quad \text{in probability}.
\]
\end{theorem}

Theorem \ref{thm1} establishes the asymptotic optimality of the proposed \(K\)-fold cross-validation weight estimator. Asymptotic optimality has served as a foundational theoretical justification for model averaging estimators, and model averaging can attain a lower optimal risk than model selection, as demonstrated by \citet{peng2022}. Most existing works, however, such as \citet{Hansen2007}, \citet{wang2010}, \citet{Hansen2012}, and \citet{zhang2013}, establish asymptotic optimality based on an in-sample squared error loss under scalar or vector responses. In contrast, the present setting involves matrix-valued responses with nuclear-norm-penalized candidate estimators, giving rise to two nontrivial complications. First, the response is a random matrix rather than a scalar or vector, so the loss is the squared Frobenius norm and the dimensionality of the response affects the risk bound analysis (in our asymptotic framework, these dimensions \(p\) and \(q\) are allowed to diverge). Second, candidate models are constructed through nuclear-norm regularization to exploit the low-rank structure; this induces shrinkage and further complicates the theoretical analysis.  To overcome these difficulties, we   develop a novel approach for bounding the difference between the \(K\)-fold cross-validation criterion and the prediction risk function, and establish asymptotic optimality with respect to the out-of-sample prediction risk.

Define the risk function $\tilde{R}(\bm{w}) = \mathbb{E}\|\boldsymbol{\mu}^*(\bm{w})-\boldsymbol{\mu}\|_F^2$, and let $\xi^*_n = \inf_{\bm{w} \in \mathcal{W}} \tilde{R}(\bm{w})$. Denote the optimal weights $\bm{w}^0 = \arg\min_{\bm{w} \in \mathcal{W}} \tilde{R}(\bm{w})$. Let $\lambda_{\min}(\boldsymbol{A})$ and $\lambda_{\max}(\boldsymbol{A})$ be the smallest and largest eigenvalues of a symmetric matrix $\boldsymbol{A}$, respectively.
Denote $\bm{\Gamma}_1 = \bigl(\operatorname{vec}(\boldsymbol{\mu}^*_{(1)}), \dots, \operatorname{vec}(\boldsymbol{\mu}^*_{(M)})\bigr) \in \mathbb{R}^{pqn \times M}$ and $\bm{\Gamma} = \bm{\Gamma}_1^\top \bm{\Gamma}_1 \in \mathbb{R}^{M \times M}$, where $\boldsymbol{\mu}^*_{(m)} = (\boldsymbol{\mu}^*_{(m),1}, \dots, \boldsymbol{\mu}^*_{(m),n}) \in \mathbb{R}^{p \times qn}$. We next establish the convergence rate of the $K$-fold cross-validation based weight estimator to the infeasible optimal weight vector $\bm{w}^0$. We need the following additional regularity conditions.

\begin{assumption}\label{assump7}
    There exist positive constants \(\kappa_1\) and \(\kappa_2\), such that
$0 < \kappa_1 < \lambda_{\min}(\bm{\Gamma}/pqn) \leq \lambda_{\max}(\bm{\Gamma}/pqn) < \kappa_2 < \infty,$
 in probability tending to one.
\end{assumption}

\begin{assumption}
\label{assump8}
$ (\sqrt{p}+\sqrt{q})^2 (\xi_n^{*})^{-1}n^{-2\delta} = o(1)$,
where $\delta$ is a positive constant.
\end{assumption}

Assumption \ref{assump7} requires the smallest and largest eigenvalues of $\bm{\Gamma}/pqn$ to be bounded away from zero and infinity with probability tending to one. Similar eigenvalue conditions are imposed in \citet{Liao2020}, \citet{lu2015},  and \citet{Hansen2012}.
Assumption \ref{assump8} is a rate condition that guarantees the stochastic
remainder terms in the expansion of $CV(\bm{w})$ to be asymptotically
negligible relative to the leading term. It requires that the optimal approximation error
$\xi_n^{*}$ does not decay faster than $(\sqrt{p}+\sqrt{q})^{2}n^{-2\delta}$.

\begin{theorem}
\label{thm2}
If $\bm{w}^0$ is an interior point of $\mathcal{W}$ and Assumptions \ref{assump1}, \ref{assump2}, and \ref{assump6}-\ref{assump8} are satisfied, then there exists a local minimizer $\hat{\bm{w}}$ such that
\[
\|\hat{\bm{w}} - \bm{w}^0\| = O_p\left((\xi_n^*)^{1/2} n^{-1/2 + \delta}(pq)^{-1/2}\right).
\]
\end{theorem}

Theorem \ref{thm2} shows that the convergence rate of $\hat{\bm{w}}$ is determined by the sample size
$n$, the minimized squared risk $\xi_n^*$, and the response dimensions $p$ and $q$. For a given rate of $n$, the convergence rate is governed by the ratio
$\xi_n^*/(pq)$. The smaller this ratio is, or the more slowly it diverges, the faster $\hat{\bm{w}}$ converges to $\bm{w}^0$.

\subsection{Consistency}

We now establish the convergence rate of the proposed model averaging estimator when the candidate model set contains at least one correct model.
Following \cite{Zhang2019}, we define the just-fitted model as the candidate model that includes exactly the covariates in the data-generating model. Without loss of generality, reorder the candidate models so that models $1, \dots, s_0$ are  underfitted models (lacking some true covariates), model $s_0 +1$ is just-fitted, and models $s_0 + 2, \dots, M$ are overfitted (including extraneous covariates), where $s_0$ denotes the number of underfitted candidate models. Both the just-fitted model  and the overfitted models are correct models. Assume that the tuning parameter is of the order $\lambda_{m}\asymp(\sqrt{p}+\sqrt{q})/\sqrt{n}$. We next establish the convergence rate of the model averaging estimator $\widehat{\bm{B}}(\widehat{\bm{w}})=\sum_{m=1}^M \hat{w}_m \widehat{\bm{B}}_{(m)}$ to the true coefficient matrix $\bm{B}$ under the following additional regularity conditions.

\begin{assumption}\label{assump9}
There exist positive constants $c_{\min}$ and $c_{\max}$ such that, with probability tending to one,
$
c_{\min} \leq \lambda_{\min}\!\left( \frac{1}{n} \sum_{i=1}^n \boldsymbol{X}_i \boldsymbol{X}_i^\top \right)
\leq \lambda_{\max}\!\left( \frac{1}{n} \sum_{i=1}^n \boldsymbol{X}_i \boldsymbol{X}_i^\top \right) \leq c_{\max}.
$
\end{assumption}

\begin{assumption}\label{assump10}
There exists a fixed constant $r_0<\infty$ such that $r_0<\min(p,q)$,
$
\max_{1\le l\le s}\operatorname{rank}(\boldsymbol B_l)\le r_0$, and
$
\max_{1\le m\le M}\max_{l \in \mathcal{C}_m}\operatorname{rank}(\boldsymbol B_{(m),l}^*)\le r_0.
$
\end{assumption}

\begin{assumption}\label{assump:cov-coef-bound}
There exist constants $C_X>0$ and $C_B>0$ such that
\[
\max_{1\le i\le n}\max_{1\le l\le s}|X_{il}|\le C_X,
\qquad
\max_{1\le l\le s}\|\bm{B}_l\|_{\max}\le C_B,
\qquad
\max_{1\le m\le M}\max_{l'\in\mathcal{C}_m}\|\bm{B}^*_{(m),l'}\|_{\max}\le C_B.
\]
\end{assumption}

\begin{assumption}\label{EA}
Let $a_n=(\sqrt{p}+\sqrt{q})/\sqrt{n}$.
For $m=1,\ldots,M$, define the pseudo-true coefficient matrices $\bm{B}^*_{(m)}=\arg\min_{\bm{B}_{(m)}}\mathbb{E}\|\bm{Y}_i-\sum_{l'\in\mathcal{C}_m}X_{il'}\bm{B}_{(m),l'}\|_F^2$,
the pseudo-true residual $\bm{E}^*_{(m),i}=\bm{Y}_i-\sum_{l'\in\mathcal{C}_m}X_{il'}\bm{B}^*_{(m),l'}$,
and the score matrices
$
\bm{A}_{(m),l}=\frac{1}{n}\sum_{i=1}^n X_{il}\,\bm{E}^*_{(m),i}
$,
$\bm{A}^{[-k]}_{(m),l}=\frac{1}{n-|\mathcal{I}_k|}\sum_{i\notin\mathcal{I}_k} X_{il}\,\bm{E}^*_{(m),i}$, $l\in\mathcal{C}_m$.
If $\lambda_m\ge c_0 a_n$ for some sufficiently large constant $c_0>0$, then there exists $\rho\in(0,1)$ such that with probability tending to one,
\begin{equation}\label{eq:score-bound}
\max_{1\le m\le M}\ \max_{l\in\mathcal{C}_m}
\frac{\|\bm{A}_{(m),l}\|_{\mathrm{op}}}{\lambda_m}
\le \rho,
\qquad
\max_{1\le m\le M}\ \max_{l\in\mathcal{C}_m}\ \max_{1\le k\le K}
\frac{\|\bm{A}^{[-k]}_{(m),l}\|_{\mathrm{op}}}{\lambda_m}
\le \rho.
\end{equation}
\end{assumption}

{Assumption \ref{assump9} requires the largest and smallest eigenvalues of the matrix
$\frac{1}{n} \sum_{i=1}^n \boldsymbol{X}_i \boldsymbol{X}_i^\top$
to be bounded, which is analogous to Condition C.1 of \citet{Zhao2020} and Condition 4 of \cite{Bu2025}.
Assumption \ref{assump10} imposes a low-rank condition on both  the true coefficient matrices and the pseudo-true coefficient matrices.
 This assumption is standard in the nuclear-norm regularization literature, see \citet{Kong2020} and \citet{Negahban2011}.
 Assumption \ref{assump:cov-coef-bound} imposes a uniform boundedness condition on the covariates and on both the true and pseudo-true coefficient matrices.
 }
 Assumption \ref{EA} states that the operator norms of the score matrices are dominated by the tuning parameter $\lambda_m$. When the $m$th candidate model is correct, $\bm{E}^*_{(m),i}=\bm{E}_i$ and
\eqref{eq:score-bound} holds automatically under Assumptions \ref{assump6}
and \ref{assump:cov-coef-bound}. Hence, Assumption \ref{EA} is a restriction for misspecified
candidate models, whose pseudo-true residuals additionally contain the
approximation bias $\bm{\mu}_i-\bm{\mu}^*_{(m),i}$.

\begin{proposition}\label{lem:rankbound}
Under Assumptions \ref{assump1}, \ref{assump9}, and \ref{EA}, there exist constants
$r_1< \infty$ and $r_2 < \infty$ such that
$
\max_{1 \le m \le M}\ \max_{l \in \mathcal{C}_m}
\operatorname{rank}\bigl(\hat{\bm{B}}_{(m),l}\bigr) \le r_1,
$
$
\max_{1 \le m \le M}\ \max_{l \in \mathcal{C}_m}\ \max_{1 \le k \le K}
\operatorname{rank}\bigl(\hat{\bm{B}}^{[-k]}_{(m),l}\bigr) \le r_2,
$
and consequently
$
\max_{1 \le m \le M}\ \max_{l \in \mathcal{C}_m}\ \max_{1 \le k \le K}
\operatorname{rank}\bigl(\hat{\bm{B}}^{[-k]}_{(m),l}-\hat{\bm{B}}_{(m),l}\bigr)
\le r_1+r_2,
$
with probability tending to one.
\end{proposition}

Proposition \ref{lem:rankbound} shows that, although the dimensions $p$ and $q$ are allowed to diverge, both $\hat{\bm{B}}_{(m),l}$ and $\hat{\bm{B}}^{[-k]}_{(m),l}$ have bounded rank with probability tending to one. It implies that the difference $\hat{\bm{B}}^{[-k]}_{(m),l}-\hat{\bm{B}}_{(m),l}$
has rank at most $r_1+r_2$. This result is crucial for establishing the convergence rate in Theorem \ref{thm3}.

\begin{theorem}
\label{thm3}
Suppose the candidate set contains at least one correct model. Under Assumptions \ref{assump1}, \ref{assump2}, \ref{assump6}, and \ref{assump9}-\ref{EA}, we have
$$
\|\widehat{\bm{B}}(\widehat{\bm{w}}) - \bm{B}\|_F = O_p\left(\frac{\sqrt{p}+\sqrt{q}}{\sqrt{n} } \right).
$$
\end{theorem}

Theorem \ref{thm3} establishes that, when the candidate set contains at least one
correct model, the $K$-fold cross-validation weighted model averaging
estimator $\widehat{\bm{B}}(\widehat{\bm{w}})$ converges to the true
coefficient matrix $\bm{B}$ at the rate $(\sqrt{p}+\sqrt{q})/\sqrt{n}$.
This result complements Theorem 1, which concerns the asymptotic optimality
of the prediction when all candidate models may be misspecified, and thus
provides an estimation consistency guarantee in the correctly specified regime.

\subsection{Properties of Weights}
We now focus on the properties of the estimated weight vector $\hat{\boldsymbol w}$ when the correct models are included among the candidate models. Define $\tilde{\bm{B}}^{[-k]}_{(m)} = \bigl[\tilde{\boldsymbol{B}}^{[-k]}_{(m),1}, \dots, \tilde{\boldsymbol{B}}^{[-k]}_{(m),s}\bigr] \in \mathbb{R}^{p \times qs}$, whose $l$-th block is $\tilde{\boldsymbol{B}}^{[-k]}_{(m),l} = \hat{\boldsymbol{B}}^{[-k]}_{(m),l}$ if $l \in \mathcal{C}_m$, and $\tilde{\boldsymbol{B}}^{[-k]}_{(m),l} = \bm{0}_{p \times q}$ otherwise.
Define
$
\widetilde{\bm{B}}_{(m)}^* = \bigl[\tilde{\boldsymbol{B}}_{(m),1}^*, \dots, \tilde{\boldsymbol{B}}_{(m),s}^*\bigr] \in \mathbb{R}^{p \times qs}
$, whose $l$-th block is $\tilde{\boldsymbol{B}}_{(m),l}^*={\boldsymbol{B}}^*_{(m),l}$ if $l \in \mathcal{C}_m$, and $\tilde{\boldsymbol{B}}_{(m),l}^*=\bm{0}_{p \times q}$ otherwise.
Define
$
\bm{D}_{s_0} = \Bigl( \operatorname{vec}(\widetilde{\bm{B}}_{(1)}^* - \widetilde{\bm{B}}_{(s_0+1)}^*),\; \dots,\;
\operatorname{vec}(\widetilde{\bm{B}}_{(s_0)}^* - \widetilde{\bm{B}}_{(s_0+1)}^*) \Bigr)\in \mathbb{R}^{pqs \times s_0}
$. For each fold $k$, define
$
\Delta_k = \Bigl( \operatorname{vec}\bigl(\tilde{\bm{B}}^{[-k]}_{(1)} - \tilde{\bm{B}}^{[-k]}_{(s_0+1)}\bigr),\; \dots,\; \operatorname{vec}\bigl(\tilde{\bm{B}}^{[-k]}_{(s_0)} - \tilde{\bm{B}}^{[-k]}_{(s_0+1)}\bigr) \Bigr)\in \mathbb{R}^{pqs \times s_0}.
$
For observation $i$, set $\Delta_i = \Delta_k$ if $i \in D_k$.
Define $\mathcal{X}_i = (\boldsymbol{X}_i)^\top \otimes I_{pq} \in \mathbb{R}^{pq \times pqs}$, where $\otimes$ denotes the Kronecker product and $I_{pq}$ is the $pq\times pq$ identity matrix. Let $\tilde{\Delta} = \frac{1}{n}\sum_{i=1}^n \Delta_i$ and denote $\hat{w}_{\text{under}} = \sum_{s=1}^{s_0} \hat{w}_s$ as the total weight assigned to the underfitted models.

\begin{assumption}\label{assump12}
There exists a constant $c_1>0$ such that, with probability tending to one,
\[
\lambda_{\min}\!\left( \frac{1}{n} \sum_{i=1}^n \Delta_i^\top \mathcal{X}_i^\top \mathcal{X}_i \Delta_i \right)
\ge c_1 \, \lambda_{\min}\!\bigl( \tilde{\Delta}^\top \tilde{\Delta} \bigr)>0.
\]
\end{assumption}

\begin{assumption}\label{assump13}
$
\sqrt{pq}(\sqrt{p}+\sqrt{q})n^{-1/2} \left[ \lambda_{\min}\!\left( \bm{D}_{s_0}^\top \bm{D}_{s_0} \right) \right]^{-1} = o(1).
$
\end{assumption}

\begin{assumption}\label{assump14}
There exists a constant $C_{\max} > 0$ such that
$
 \|\bm{B}^*_{(m)}\|_F \leq C_{\max} \sqrt{pq}.
$
\end{assumption}

Assumption \ref{assump12} requires that the minimum eigenvalue of $\frac{1}{n}\sum_{i=1}^n\Delta_i^\top\mathcal{X}_i^\top\mathcal{X}_i\Delta_i$ be bounded below by $c_1\lambda_{\min}(\tilde{\Delta}^\top\tilde{\Delta})$. To illustrate the plausibility of Assumption \ref{assump12}, consider the
special case where $p=q=1$ and $s_0=1$, so that the response is scalar and
$\Delta_i$ reduces to an vector $\delta \in \mathbb{R}^s$.
In this case,
$
\frac{1}{n} \sum_{i=1}^n \Delta_i^\top \mathcal{X}_i^\top \mathcal{X}_i
\Delta_i
=
\frac{1}{n} \sum_{i=1}^n \delta^\top \bm{X}_i \bm{X}_i^\top \delta
=
\frac{1}{n} \sum_{i=1}^n (\bm{X}_i^\top \delta)^2 .
$
If $\mathbb{E}[\bm{X}_i \bm{X}_i^\top]$ is
positive definite, then by the law of large numbers,
$
\frac{1}{n} \sum_{i=1}^n (\bm{X}_i^\top \delta)^2
\asymp
\delta^\top \mathbb{E}[\bm{X}_i \bm{X}_i^\top] \delta
\ge
c \, \|\delta\|^2
=
c \, \lambda_{\min}(\delta^\top \delta),
$
which is exactly the scalar version of Assumption \ref{assump12}.
Assumption \ref{assump13} requires that
$\lambda_{\min}(\bm{D}_{s_0}^\top\bm{D}_{s_0})$
diverges faster than
$\sqrt{pq}(\sqrt{p}+\sqrt{q}) n^{-1/2}$.
Since $\bm{D}_{s_0}$ captures the parameter differences between underfitted and just-fitted models, this ensures the underfitted models are far enough from the true one to be identified. This is similar to Condition~7 of \citet{Bu2025}, which uses a comparable condition in tensor regression. 
 {Assumption \ref{assump14} bounds $\|\bm{B}^*_{(m)}\|_F$ by $O(\sqrt{pq})$,
which is the natural scale of a generic $p\times q$ matrix.
Combined with the covariate condition $\mathbb{E}\|\boldsymbol{X}_i\|^2=O(1)$ in
Assumption~\ref{assump2}(i), it implies $\|\boldsymbol{\mu}^*_{(m),i}\|_F=O(\sqrt{pq})$,
consistent with the scale imposed on $\boldsymbol{\mu}^*_{(m),i}$ in Assumption~\ref{assump2}(iii).}

\begin{theorem}
\label{thm4}
Suppose the candidate set contains at least one correct model.
If Assumptions \ref{assump1}, \ref{assump2}, \ref{assump6}, and \ref{assump12}-\ref{assump14} hold, then
$
\hat{w}_{\text{under}} = o_p(1).
$
\end{theorem}

Theorem \ref{thm4} shows that the proposed method can automatically discriminate against underfitted models. As the sample size increases, the weight assigned to underfitted models converges to zero in probability, implying that the final model averaging estimator is asymptotically determined only by the correct models.

\section{Simulation Studies}\label{sec:simulation}
In this section, we conduct extensive simulation studies to assess the predictive performance and robustness of the proposed MRMA method. Section \ref{sec:setup} introduces the simulation setup,  and Section \ref{sec:simresult} reports the simulation results.

\subsection{Simulation Setup}\label{sec:setup}
To comprehensively assess the finite-sample performance of the proposed MRMA method, we conduct simulation studies to examine the effects of several key factors, including signal strength, covariate correlation, response matrix dimensions, sample size, and noise level. We compare the proposed method with several competing approaches in terms of prediction accuracy to demonstrate its effectiveness and robustness. Specifically, we consider the following four scenarios.

\begin{figure}[htp]
    \centering
    \includegraphics[width=0.9\linewidth]{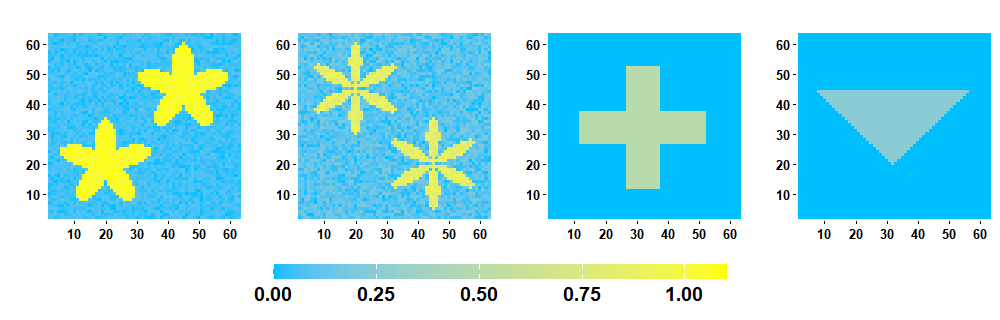}
    \caption{The four  true coefficient matrices for Scenario 1.}
    \label{fig-sim1}
\end{figure}

\textbf{Scenario 1 (Nested candidate models with heterogeneous coefficient patterns).}
We generate $n$  samples, where each sample consists of a $p \times q$ matrix response  and $s = 4$ covariates. The covariate vectors $\bm{X}_i$ are independently generated from $N(\bm{0}, \bm{\Sigma}_x)$, where $\bm{\Sigma}_x = (\sigma_{x,ll'})$ has an autoregressive structure with $\sigma_{x,ll'} = \rho_1^{|l-l'|}$ for $1 \le l,l' \le s$. The four coefficient matrices, $\{\bm{B}_l\}_{l=1}^4$, are shown in Figure \ref{fig-sim1}, each containing a localized nonzero region of interest (ROI) and zeros elsewhere.
The error vectors $\operatorname{vec}(\bm{E}_i)$ are independently generated from $N(\bm{0}, \bm{\Sigma}_e)$, where each entry of $\bm{E}_i$ has variance $\sigma_e^2$ and the correlation between $\bm{E}_{i,jk}$ and $\bm{E}_{i,j'k'}$ is $\rho_2^{|j-j'|+|k-k'|}$ for $1 \le j,j' \le p$ and $1 \le k,k' \le q$, with $\rho_2 = 0.5$. The matrix responses are generated from
$
\bY_i = \sum_{l=1}^4 X_{il} \bB_l + \bE_i,\ i=1,\dots,n.
$

\textbf{Scenario 2 (Nested candidate models with a common coefficient pattern).}
This scenario is identical to Scenario 1, except that the four true coefficient matrices $\{\bm{B}_l\}_{l=1}^4$ share the same spatial pattern, as shown in Figure S1 of the Supplementary Material. The nonzero entries within the ROI take values $1$, $0.75$, $0.5$, and $0.25$ for $\bm{B}_1,\ldots,\bm{B}_4$, respectively, so that the four signals decrease in strength while preserving the same rank structure and sparsity pattern.

\textbf{Scenario 3 (Misspecified nested candidate models).}
This scenario evaluates the performance under model misspecification, where the true data-generating process includes a relevant covariate omitted during estimation. The basic setup is the same as in Scenario 2, except that the response matrices are generated from
$
\bm{Y}_i = \sum_{l=1}^5 X_{il}\bm{B}_l + \bm{E}_i, \quad i=1,\ldots,n,
$
with $s=5$ covariates, while only the first four covariates are used for estimation. The first four coefficient matrices $\{\bm{B}_l\}_{l=1}^4$ remain identical to those in Scenario 2, and the fifth matrix $\bm{B}_5$ shares the same spatial pattern but carries a weaker signal value of $0.2$. Since the fifth relevant covariate is omitted from all candidate models, none of them is correctly specified.

\textbf{Scenario 4 (Misspecified tuning-parameter-based candidate models).}
This scenario examines the performance of the proposed method when candidate models are constructed using the same set of covariates but different tuning parameters, under the same misspecified setting as in Scenario 3. Specifically, based on the first four covariates, we fit the model over a grid of 10 tuning parameters, $\{\lambda_1, \ldots, \lambda_{10}\}$, and treat the resulting estimators as distinct candidate predictors. This leads to the candidate set whose elements are distinguished solely by the tuning parameter hence exhibit different levels of sparsity and shrinkage.

We compare the proposed MRMA method with the following approaches.
\begin{itemize}
    \item \textbf{EMA}: the equal-weight model averaging estimator, which assigns equal weights to all candidate models.

    \item \textbf{CMA}: the constrained cross-validated model averaging estimator, obtained by minimizing the same objective function as the MRMA, but subject to the additional constraint $\sum_{m=1}^M w_m = 1$.

    \item \textbf{Lasso}: the Lasso estimator, which applies an $\ell_1$-norm penalty to the vectorized coefficient matrices to induce sparsity.

    \item \textbf{L2RM}: the low-rank matrix regression estimator proposed by \citet{Kong2020}.
\end{itemize}

For each scenario, we vary the response matrix dimensions over $p = q \in \{48, 64, 96\}$, the covariate correlation over $\rho_1 \in \{0, 0.2, 0.4, 0.6, 0.8\}$, the noise level over $\sigma_e \in \{3, 5, 7\}$, and the sample size over $n \in \{100, 200, 300\}$, and evaluate the predictive performance of the competing methods under these settings. Specifically, for each  replication we generate an independent test sample of size $n_T = 500$ from the same data-generating mechanism as the training data. For the $i$th test observation, the true mean response is $\bm{\mu}_i = \sum_{l=1}^s X_{il} \bm{B}_l$,
and its predicted counterpart is denoted by $\hat{\bm{\mu}}_i$. We measure the prediction accuracy by
$
\mathrm{PE} = \frac{1}{n_T}\sum_{i=1}^{n_T} \|\bm{\mu}_i - \hat{\bm{\mu}}_i\|_F^2,
$
which serves as an empirical approximation to $\mathbb{E}\|\bm{\mu} - \hat{\bm{\mu}}\|_F^2$. All reported results are based on the average of  $100$ independent repetitions.

\subsection{Simulation Results}\label{sec:simresult}

\begin{figure}[htp]
    \centering
    \includegraphics[width=0.8\linewidth]{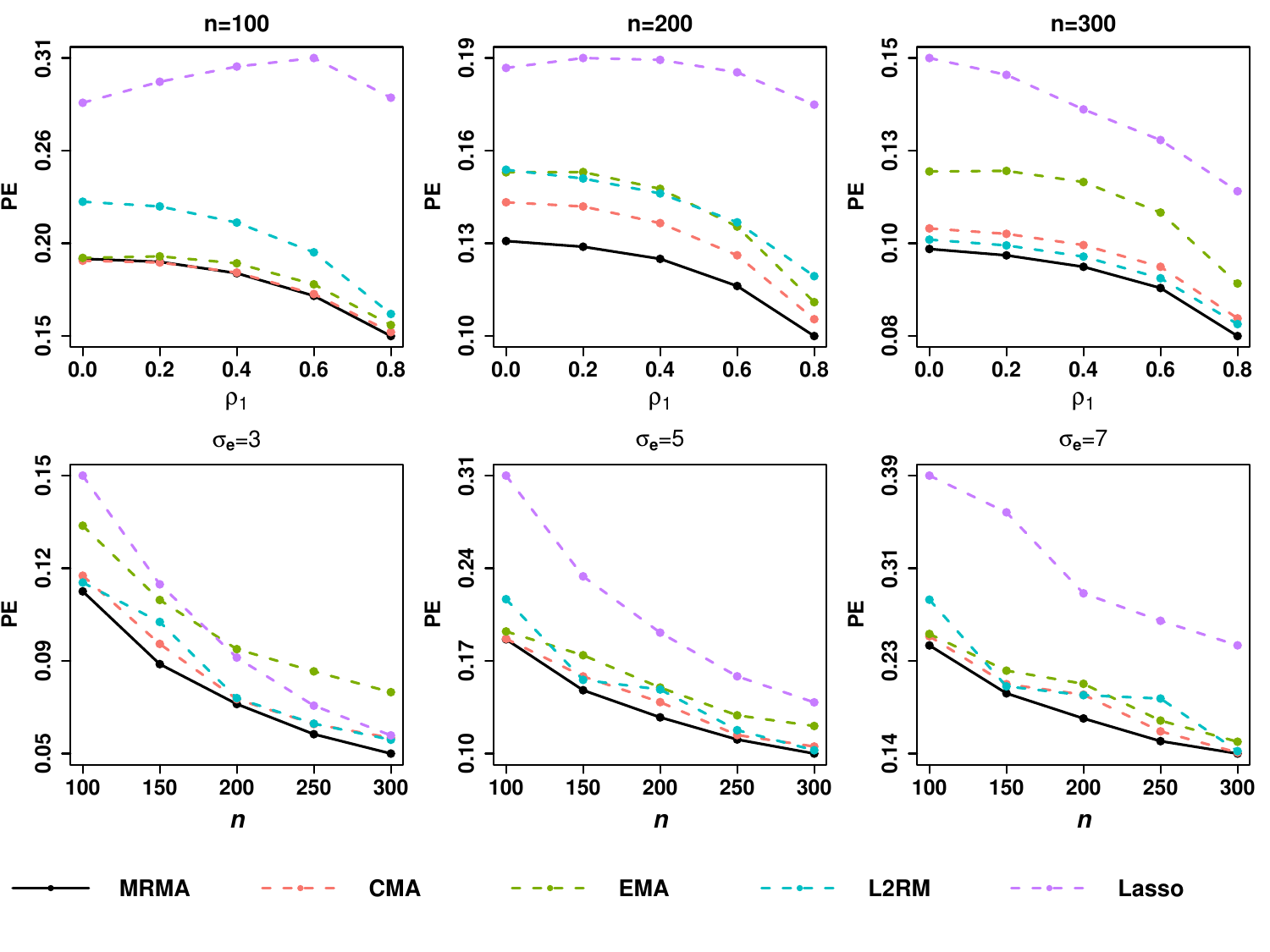}
    \caption{Simulation results for Scenario 1. }
    \label{sce1}
\end{figure}

\begin{figure}[htp]
    \centering
    \includegraphics[width=0.8\linewidth]{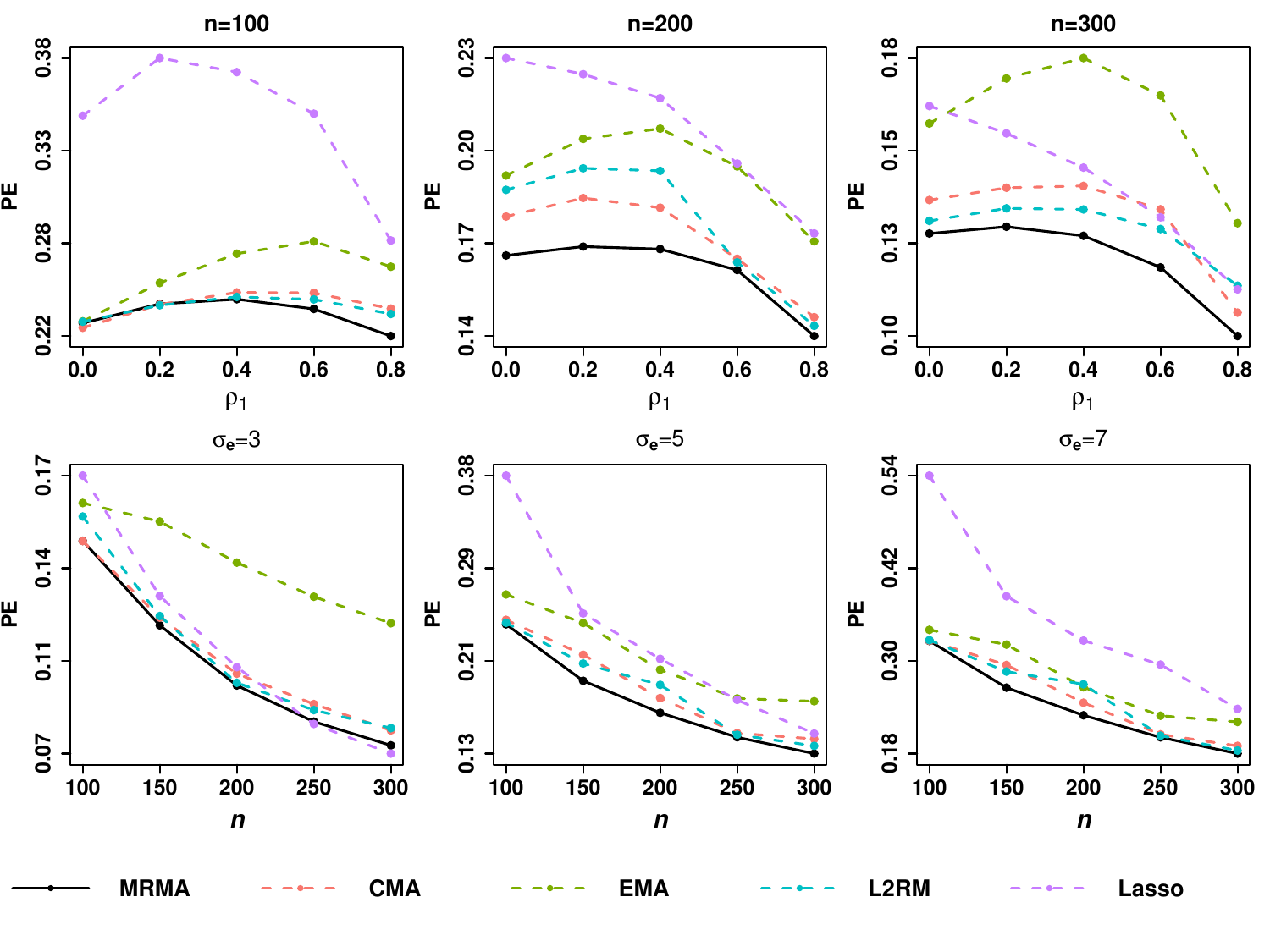}
    \caption{Simulation results for Scenario 3. }
    \label{sce3}
\end{figure}

Figures \ref{sce1}--\ref{sce3} present the prediction results for Scenarios 1 and 3, respectively, under different values of  $n$, $\rho_1$, and $\sigma_e$. The results for Scenarios 2 and 4 are similar and are therefore provided in Figures S2--S3 of the Supplementary Material. In these figures, we set $p=q=64$. The upper panels fix $\sigma_e = 5$ and vary $n$ and $\rho_1$, whereas the lower panels fix $\rho_1 = 0.4$ and vary $n$ and $\sigma_e$. The  results for $p=q \in \{48,64,96\}$ are provided in Figures S4--S7 in the Supplementary Material.

Figure \ref{sce1} presents the prediction errors of the competing methods under different combinations of $n$, $\rho_1$, and $\sigma_e$ in Scenario 1. In the upper panels, with $\sigma_e=5$ fixed, the prediction error generally decreases as both the sample size $n$ and the covariate correlation $\rho_1$ increase. In the lower panels, with $\rho_1=0.4$ fixed, the prediction error decreases steadily as $n$ increases, whereas a higher noise level $\sigma_e$ leads to uniformly larger prediction errors for all methods.

Across all settings, the proposed MRMA method consistently achieves the smallest prediction error or performs very close to the best competitor. The advantage of MRMA is particularly evident when the sample size is small or the noise level is high. Among the competing methods, CMA generally performs closest to MRMA, while EMA and L2RM tend to yield larger prediction errors. The Lasso estimator performs worst overall and appears to be the most sensitive to noise. As $n$ increases, the performance gaps among the model averaging methods become smaller, although MRMA remains the best-performing method in nearly all cases.

Figure \ref{sce3} reports the prediction errors in Scenario 3. It can be seen that, in this misspecified setting, the prediction errors are generally larger than those in Scenario 2. Even in this more challenging setting, MRMA still achieves the best overall performance across most configurations. The upper panels show that PE decreases as $n$ increases and tends to become smaller when $\rho_1$ is large, whereas the lower panels show that PE decreases with $n$ and increases with $\sigma_e$. These findings demonstrate the robustness of MRMA under model misspecification.

In summary, the simulation results suggest that MRMA compares favorably with the competing methods across all four scenarios and over a range of sample sizes, covariate correlations, noise levels, and response matrix dimensions. 

\section{Empirical Application}\label{sec:application}
To illustrate the practical utility of the proposed MRMA method, we analyze data from the Imaging Database for Epilepsy and Surgery \citep[IDEAS;][]{Taylor2025,Taylor2026}. This publicly available neuroimaging resource contains multimodal magnetic resonance imaging (MRI) measures, including T1-weighted, fluid-attenuated inversion recovery (FLAIR), and diffusion MRI, together with demographic and clinical information for 314 individuals. 

Our analysis focuses on imaging-derived measurements from anatomically related subcortical regions. For each subject, these measurements are organized into a matrix response to preserve their intrinsic two-way structure. This formulation is well suited to the scientific setting, as the outcome is indexed simultaneously by multiple regional or modality-specific dimensions, rather than by a single scalar summary. The aim is to predict the matrix-valued imaging outcome from  clinical and demographic covariates while accounting for uncertainty in model specification.

In this application, we construct matrix-valued responses from T1-weighted MRI scans to characterize morphological variation in the left and right hippocampi. For each subject $i=1,\ldots,n$, let $\boldsymbol{Y}_i^L \in \mathbb{R}^{80 \times 120}$ and $\boldsymbol{Y}_i^R \in \mathbb{R}^{80 \times 120}$ denote the normalized radial distance maps for the left and right hippocampus, respectively. We analyze the two hemispheres separately by fitting the proposed model to $\boldsymbol{Y}_i^L$ and $\boldsymbol{Y}_i^R$ in turn. Each radial distance map provides a two-dimensional representation of three-dimensional hippocampal shape. Owing to the anatomical regularity of hippocampal morphology, these matrices are expected to exhibit an approximately low-rank structure, which motivates the use of low-rank matrix regression.

 We consider four clinically relevant covariates: the normalized mean FLAIR signal intensity in the hippocampus (\texttt{Flair}), the surrogate marker of hippocampal sclerosis; the biological sex (\texttt{Sex}); the approximate monthly frequency of focal-to-bilateral tonic-clonic seizures during the 12 months prior to surgery (\texttt{Fqfus}); and the normalized hyperintense volume in the hippocampus on FLAIR images (\texttt{Hyperintensity}), which measures the extent of tissue abnormality. After removing subjects with missing values in either the response matrices or the four covariates, the final analytic sample consists of 233 subjects. Details of the data preprocessing procedure are provided in Section C.1 of the Supplementary Material.

\begin{table}[htbp]
  \centering
  \small
  \renewcommand{\arraystretch}{1.8} 
  \caption{Prediction performance of different methods on the hippocampal  data from the IDEAS.}
  \label{tab:example}
  \begin{tabular*}{\textwidth}{@{\extracolsep{\fill}}cccccccc}
    \hline
     Hippocampal & Train/Test Split & Metric & MRMA & CMA & EMA & L2RM & Lasso \\
      \hline
    Right & 7/3 & MSE ($\times 10^{-3}$) & \textbf{3.266} & 3.275 & 3.275 & 3.270 &3.280  \\
     &  & MAE ($\times 10^{-2}$)& \textbf{2.607} & 2.617 & 2.614 & 2.619 &2.686 \\
    \hline
    Right & 8/2 & MSE ($\times 10^{-3}$) & \textbf{3.250} & 3.258 & 3.257 & 3.252 &3.259  \\
     &  & MAE ($\times 10^{-2}$)& \textbf{2.604} & 2.612 & 2.609 & 2.613 &2.692 \\
     \hline
    Left & 7/3 & MSE ($\times 10^{-3}$) & \textbf{3.384} & 3.392 & 3.393 & 3.384 &3.396  \\
     &  & MAE ($\times 10^{-2}$)& \textbf{2.523} & 2.529 & 2.529 & 2.528 &2.746 \\
    \hline
    Left & 8/2 & MSE ($\times 10^{-3}$) & \textbf{3.336} & 3.346 & 3.342 & 3.337 &3.350  \\
     &  & MAE ($\times 10^{-2}$)& \textbf{2.512} & 2.517 & 2.515 & 2.516 &2.739 \\
    \hline
  \end{tabular*}
  \label{tab:hippo}
\end{table}

In empirical applications, the true model structure is typically unknown, and there is no natural ordering among the covariates. We therefore adopt the tuning-parameter-based candidate construction strategy. Specifically, each candidate model includes all four covariates, and we consider a tuning-parameter grid $\Lambda=\{\lambda_1,\dots,\lambda_6\}$ with six equally spaced values on the interval $[e^{-4}, e^{-2}]$. To assess predictive performance under model uncertainty, we randomly split the data into training and test sets using 7:3 and 8:2 ratios. Prediction accuracy is evaluated on the test set using the mean squared error (MSE) and mean absolute error (MAE). For the left hippocampus, these are defined as
$
\mathrm{MSE}^{L}
=\frac{1}{n_{\mathrm{test}}}\sum_{i=1}^{n_{\mathrm{test}}}
\bigl\|\bm{Y}_i^{L}-\hat{\bm{Y}}_i^{L}\bigr\|_{F}^{2},
\quad
\mathrm{MAE}^{L}=\frac{1}{n_{\mathrm{test}}}\sum_{i=1}^{n_{\mathrm{test}}}
\bigl\|\bm{Y}_i^{L}-\hat{\bm{Y}}_i^{L}\bigr\|_{1},
$
where $\hat{\bm{Y}}_i^{L}$ denotes the predicted left hippocampus response for subject $i$ obtained from the fitted model, $n_{\mathrm{test}}$ is the test-set size and $\|\cdot\|_{1}$ denotes the entrywise $\ell_{1}$ norm. The corresponding prediction errors for the right hippocampus are defined analogously. All reported results are based on averages over 100 replications.

Table \ref{tab:hippo} reports the out-of-sample prediction errors on the test set for the left and right hippocampal response matrices under the two train--test splitting ratios. We compare the proposed MRMA with EMA, CMA, Lasso, and L2RM. Across both hemispheres and both splitting ratios, MRMA yields the smallest mean MSE and MAE. Although the improvements over CMA, EMA, and L2RM are generally modest, MRMA shows a more noticeable gain relative to Lasso. For example, for the left hippocampus, the MAE is reduced by more than $8.1\%$ under the 7:3 split and by approximately $8.3\%$ under the 8:2 split. Overall, these results suggest that MRMA compares favorably with the competing methods in this application.

\begin{figure}
    \centering
    \begin{subfigure}{\linewidth}
        \centering
        \includegraphics[width=0.9\linewidth]{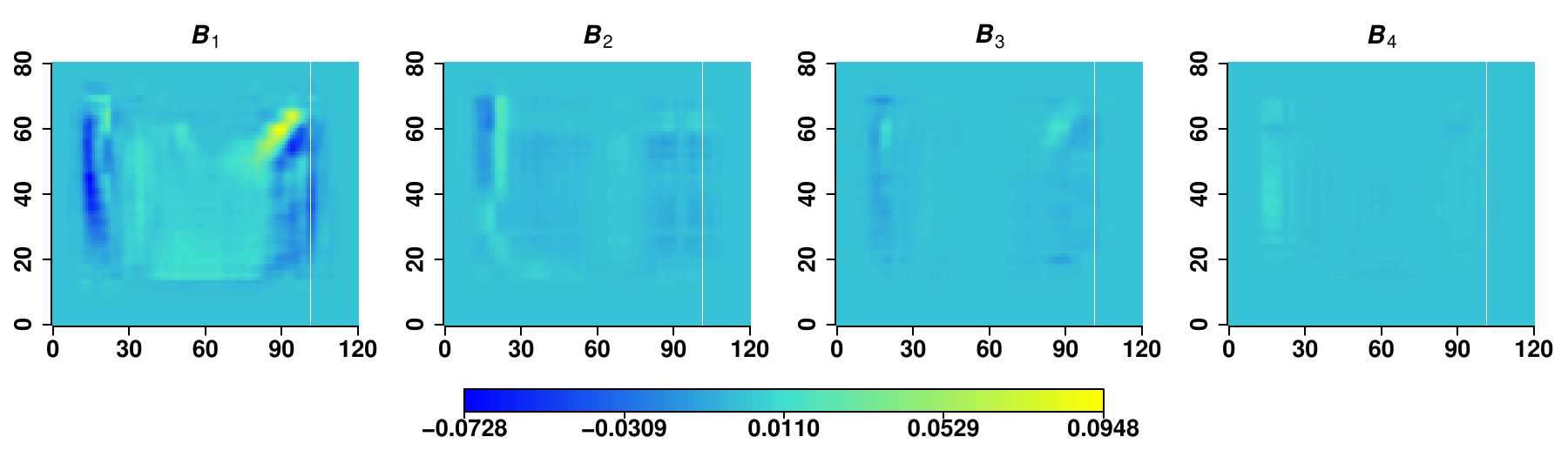}
        \caption{Left hippocampus}
        \label{fig:hipp_left}
    \end{subfigure}

    \vspace{0.5em}   

    \begin{subfigure}{\linewidth}
        \centering
        \includegraphics[width=0.9\linewidth]{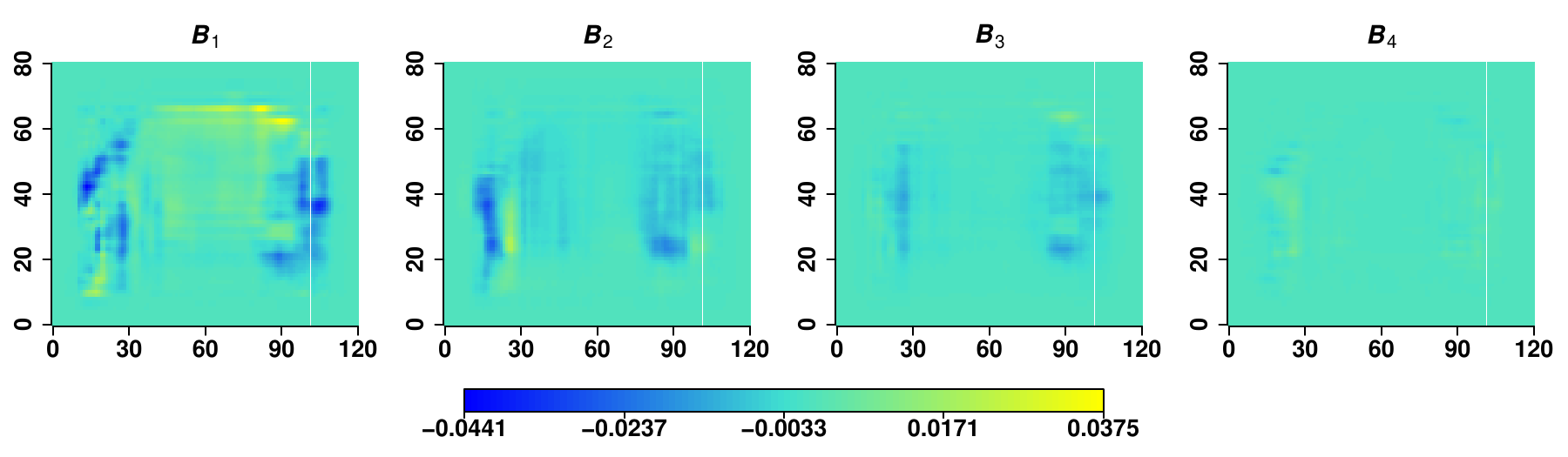}
        \caption{Right hippocampus}
        \label{fig:hipp_right}
    \end{subfigure}

    \caption{Estimated coefficient matrices for the left and right hippocampi.}
    \label{hipp}
\end{figure}

Figure \ref{hipp} presents the  estimated coefficient matrices obtained by MRMA for the left  and right  hippocampal responses. The left hippocampal matrices display markedly larger coefficient magnitudes (ranging from $0.0728$ to $0.0948$) than the right hippocampal matrices (ranging from $0.0375$ to $0.0441$), indicating stronger associations between the clinical covariates and the left hippocampus. All matrices exhibit a clear low-rank structure, supporting our modeling assumption. The covariate \texttt{Flair} shows intense localized positive loadings, predominantly in the left hippocampus, consistent with prior evidence that FLAIR hyperintensity is associated with left hippocampal microstructural abnormality, a recognized marker of sclerosis in temporal lobe epilepsy \citep{Mansouri2021}. Similarly, \texttt{Hyperintensity} is associated with spatially clustered alterations that are largely ipsilateral to the seizure focus and more pronounced on the left \citep{Mansouri2021}. By contrast, the effects of \texttt{Sex} and \texttt{Fqfus} are more diffusely distributed across the hippocampal surface, yet still exhibit greater spatial extent and magnitude on the left, consistent with their established roles in epilepsy cohorts \citep{Englot2021}.

Overall, the competitive predictive accuracy and interpretable low-rank coefficient matrices obtained by MRMA highlight its potential for identifying subtle morphological biomarkers from structural MRI in epilepsy. These findings corroborate established associations and reveal shape-based morphological patterns that may inform preoperative planning and personalized treatment strategies.

\section{Concluding Remarks}\label{sec:conclusion}

In this paper, we have developed a model averaging framework for matrix-response regression. The proposed framework provides a unified way to construct candidate models by accommodating uncertainty in both the tuning parameter and the covariate set. Model weights are selected by $K$-fold cross-validation without imposing the conventional sum-to-one constraint. Under suitable regularity conditions, we establish the asymptotic properties of the proposed model averaging estimator. Simulation studies suggest favorable finite-sample predictive performance, and an application to hippocampal imaging data illustrates the practical usefulness of the proposed method.

Several extensions deserve further study. First, extending the framework to more complex data structures, such as tensor-valued, functional,  or spatially dependent responses, is a promising direction. In addition, valid statistical inference after model averaging remains challenging and needs further investigation.

\bibliographystyle{asa}

\end{document}